\documentclass[prl, reprint, twocolumn, superscriptaddress, longbibliography]{revtex4-2}
\usepackage{amsmath,amssymb,bm}
\usepackage{mathtools}
\usepackage{graphicx}
\usepackage{xcolor}
\usepackage{tikz}
\usetikzlibrary{arrows.meta,decorations.pathmorphing}

\newcommand{\ra}{\rightleftharpoons}

\begin{document}

\title{A moving crowd is no better than a frozen one:\\ exact tracer diffusion with overtaking in one dimension}

\author{P. K. Mohanty}\thanks{pkmohanty@iiserkol.ac.in}
\affiliation{Department of Physical Sciences, Indian Institute of Science Education and Research Kolkata, Mohanpur, 741246, India.}
\affiliation{Yukawa Institute for Theoretical Physics, Kyoto University, Sakyo-ku, Kyoto, Japan.}
\date{\today}

\begin{abstract}
When particles in a narrow channel can overtake one another, a tagged particle diffuses normally, but its diffusion coefficient has been unknown. We prove that in one-dimensional mixtures it obeys a resistors-in-series law, $1/D_k=\sum_j\rho_j/r_{kj}$: every object on the line, holes included, is a resistor that the tracer crosses once. $D_k$ is independent of how the crowd moves; a crowd rearranging however fast is exactly as obstructive as a frozen one. A driven tracer drifts like a free walker with hop rate $D_k$ at any force. An exact finite-size solution and simulations confirm the law.
\end{abstract}

\maketitle

\paragraph*{Introduction.}
Diffusion was studied long before it was understood microscopically~\cite{Brown1828,Graham1833,Fick1855}. Maxwell and Stefan then described the interdiffusion of gas mixtures as the result of pairwise friction between species, frictions that add like resistances~\cite{Maxwell1867,Stefan1871}, and Einstein, Smoluchowski and Perrin made the diffusion coefficient the bridge between molecular motion and macroscopic transport~\cite{Einstein1905,Smoluchowski1906,Perrin1909}. In this early period a remarkably simple mixing rule appeared: a trace species in a gas mixture obeys $1/D=\sum_jx_j/D_j$, with $x_j$ the mole fractions and $D_j$ the values in the pure components~\cite{Blanc1908}. Blanc's rule is exact only in the dilute limit, where collisions are independent binary events. In dense systems successive displacements are correlated~\cite{BardeenHerring1951,Manning1971}; the tracer diffusion coefficient exists under broad conditions~\cite{KipnisVaradhan1986,DeMasi1989,Spohn1991}, but it is given by a variational formula that can rarely be evaluated~\cite{Quastel1992}. 

One dimension is special, because particles that cannot overtake one another keep their order forever. This \emph{single-file} constraint, first inferred for ion channels from the ratio of unidirectional fluxes~\cite{HodgkinKeynes1955}, cages a tagged particle, whose mean-square displacement grows only as $\sqrt t$~\cite{Jepsen1965,Harris1965,Levitt1973,Percus1974,AlexanderPincus1978,Arratia1983,vanBeijeren1983}. Single-file diffusion is observed for molecules in zeolites~\cite{Hahn1996} and colloids in microchannels~\cite{Wei2000,Lutz2004,Lin2005}, and its fluctuations and response are known in remarkable detail~\cite{Krapivsky2014,Imamura2017,Benichou2018,Burlatsky1996,Landim1998,Illien2013}.

Real channels, however, are rarely perfectly single file. When the channel is slightly wider than a particle, or particles can squeeze past one another, ordinary diffusion is restored at long times~\cite{Sane2010,Siems2012,Ahmadi2017,Miron2020}, but the value of the diffusion coefficient has remained open; existing estimates rely on approximations~\cite{Cividini2016}. The only exact results concern a walker crossing a \emph{static} sequence of random barriers, whose diffusion coefficient is the inverse mean barrier resistance~\cite{Alexander1981,LifsonJackson1962,Zwanzig1988}. When the barriers themselves move, one expects their motion to matter. In this Letter we show that it does not. For a broad class of one-dimensional mixtures with overtaking, the tracer diffusion coefficient is given exactly by a resistors-in-series law, which contains Blanc's rule and the random-barrier result as special cases. We also show that the law needs particles that keep their identity.

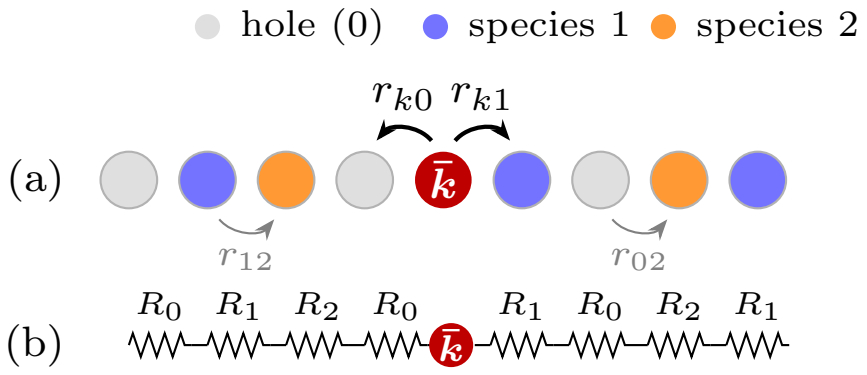
\begin{figure}[t]
\centering
\begin{tikzpicture}[scale=0.52, every node/.style={font=\footnotesize}]
  \foreach \i/\c in {0/gray!25,1/blue!55,2/orange!80,3/gray!25,5/blue!55,6/gray!25,7/orange!80,8/blue!55}{
    \fill[\c] (\i,0) circle (0.36);
    \draw[gray!60] (\i,0) circle (0.36);}
  \fill[red!75!black] (4,0) circle (0.36); \node[white] at (4,0) {$\bm{\bar k}$};
  \node[anchor=east] at (-0.6,0) {(a)};
  \draw[-{Stealth[length=4pt]},thick] (4.15,0.5) to[bend left=50] node[above]{$r_{k1}$} (4.85,0.5);
  \draw[-{Stealth[length=4pt]},thick] (3.85,0.5) to[bend right=50] node[above]{$r_{k0}$} (3.15,0.5);
  \draw[-{Stealth[length=4pt]},gray] (6.15,-0.5) to[bend right=50] node[below]{\scriptsize $r_{02}$} (6.85,-0.5);
  \draw[-{Stealth[length=4pt]},gray] (1.15,-0.5) to[bend right=50] node[below]{\scriptsize $r_{12}$} (1.85,-0.5);
  \fill[gray!25] (1,1.95) circle (0.16); \node[anchor=west] at (1.2,1.95) {\scriptsize hole (0)};
  \fill[blue!55] (3.9,1.95) circle (0.16); \node[anchor=west] at (4.1,1.95) {\scriptsize species 1};
  \fill[orange!80] (6.8,1.95) circle (0.16); \node[anchor=west] at (7.0,1.95) {\scriptsize species 2};
  \begin{scope}[yshift=-2.1cm]
  \node[anchor=east] at (-0.6,0) {(b)};
  \foreach \i/\R in {0/R_0,1/R_1,2/R_2,3/R_0}{
    \draw[decorate,decoration={zigzag,segment length=3,amplitude=2.2}] (\i,0) -- (\i+0.8,0);
    \draw (\i+0.8,0) -- (\i+1,0);
    \node[above] at (\i+0.4,0.1) {$\scriptstyle \R$};}
  \fill[red!75!black] (4.1,0) circle (0.28); \node[white] at (4.1,0) {\scriptsize$\bm{\bar k}$};
  \foreach \i/\R in {4/R_1,5/R_0,6/R_2,7/R_1}{
    \draw (\i+0.4,0) -- (\i+0.6,0);
    \draw[decorate,decoration={zigzag,segment length=3,amplitude=2.2}] (\i+0.6,0) -- (\i+1.4,0);
    \node[above] at (\i+1.0,0.1) {$\scriptstyle \R$};}
  \end{scope}
\end{tikzpicture}
\caption{(a) A tagged particle $\bar k$ in a one-dimensional mixture; neighbouring objects of types $i,j$ (holes are type 0) exchange at rate $r_{ij}$. (b) Seen from $\bar k$, the other objects form a sequence of resistors $R_j=1/r_{kj}$. The crowd's own exchanges only reorder this sequence, which leaves the resistance of any stretch unchanged.}
\label{fig:schematic}
\end{figure}

\paragraph*{Model and result.}
Every site of a one-dimensional lattice of $L$ sites holds one object of type $i\in\{0,1,\dots,S\}$; type $0$ is a hole and types $1,\dots,S$ are particle species, called A, B, C in the mixtures below. Neighbouring objects exchange places,
\begin{equation}
i\,j\ \xrightleftharpoons[r_{ji}]{r_{ij}}\ j\,i , \qquad r_{ij}=r_{ji}\ge0,
\label{eq:rates}
\end{equation}
at a rate that depends only on the two types [Fig.~\ref{fig:schematic}(a)]. Exchange with a hole is a hop, and exchange of two particles is overtaking. The densities $\rho_j=N_j/L$ are conserved, and since the rates are symmetric all configurations with given $\{\rho_j\}$ are equally likely in the steady state. A tagged particle $\bar k$ of species $k$ exchanges with its neighbours as
\begin{equation}
\bar k\,j\ \ra\ j\,\bar k\quad(\text{rate } r_{kj}),\qquad
\bar k\,k\ \ra\ k\,\bar k\quad(\text{rate } r_{kk}) ;
\label{eq:tagged_rates}
\end{equation}
the second move is invisible in any density but displaces $\bar k$. We prove that its diffusion coefficient $D_k=\lim_{t\to\infty}\langle X_t^2\rangle/2t$, with $X_t$ the displacement of $\bar k$, is
\begin{equation}
\frac{1}{D_k}=\sum_{j=0}^{S}\frac{\rho_j}{r_{kj}}=\frac{1}{L}\sum_{n=1}^{L}\frac{1}{r_{kn}}
\label{eq:law}
\end{equation}
for $L\to\infty$, with unit lattice spacing. The first sum runs over all species, holes ($j=0$) and the tracer's own species ($j=k$) included. In the second, $n$ runs over all objects on the line and $r_{kn}$ is the rate at which $\bar k$ exchanges with object $n$.

The second form is the more fundamental. Every object, of whatever kind, is a resistor $R_n=1/r_{kn}$ [Fig.~\ref{fig:schematic}(b)], and $1/D_k$ is the mean resistance per site. Species are mere bookkeeping: the law holds even when all $L$ objects are different, each a species of its own, and it covers polydisperse systems with continuously distributed rates. A hole is a resistor like any other, and so is every member of the tracer's own species: a crowd of identical copies is not free to overtake. 

\begin{figure}[t]
\centering
\includegraphics[width=\columnwidth, height=1.5in]{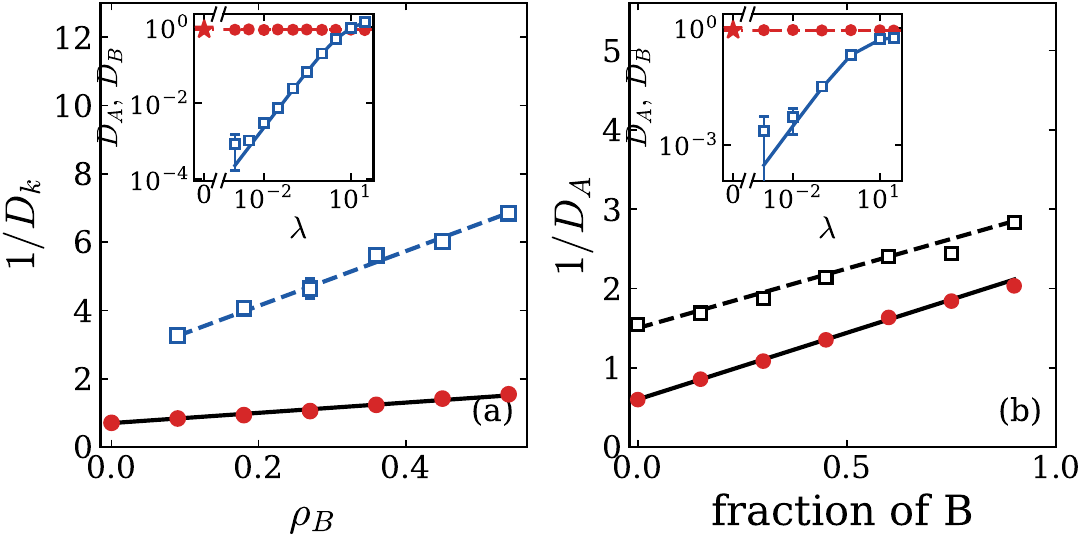}
\caption{Linearity in composition and frozen-versus-moving test, without adjustable parameters. (a) Lattice, rates of Model-1, $\rho_0=0.4$: $1/D_A$ (circles) and $1/D_B$ (squares) vs.\ $\rho_B$. Inset: $D_A$, $D_B$ vs.\ $\lambda$, which multiplies $r_{B0}$ and $r_{BB}$ (star: $\lambda=0$, B particles frozen). (b) Continuum, $\Delta_A=1$, $\Delta_B=1/2$, $(\kappa_{AA},\kappa_{AB},\kappa_{BB})=(1,1/4,1/10)$: $1/D_A$ vs.\ fraction of B for rods ($\sigma_A=1$, $\sigma_B=1/2$, coverage $\phi=0.4$; circles) and point particles (density $1/2$; squares). Inset: rods at equal coverage of A and B, $\lambda$ multiplying $\Delta_B$ and $\kappa_{BB}$. Lines: Eqs.~\eqref{eq:law} and~\eqref{eq:continuum}.}
\label{fig:tests}
\end{figure}

Three consequences stand out. First, if the tracer cannot overtake some species present ($r_{kj}=0$), then $D_k=0$ and single file is recovered; this includes a ``partial single file'' of particles that overtake others but not their own kind ($r_{kk}=0$). Second, $D_k$ is independent of every rate not involving $k$. How fast the other particles hop or overtake each other is irrelevant, and freezing them gives the same $D_k$; in that limit Eq.~\eqref{eq:law} is the random-barrier law~\cite{Alexander1981}. A dynamical property of the tracer is thus fixed by the static composition of the crowd. Third, at fixed total density $1/D_k$ is linear in composition [Fig.~\ref{fig:tests}(a)], an exact counterpart of Blanc's rule valid at any density.

\paragraph*{Frozen versus moving crowd.}
Our examples are Models 1--7, mixtures of holes and A, B, C particles whose densities and rates are listed in Table~S1~\cite{SM}. In Model-1, $\rho_A=\rho_B=0.3$ and $\rho_0=0.4$, and the law gives $D_A=0.870$. Now multiply only the B particles' own rates, $r_{B0}$ and $r_{BB}$, by $\lambda$. At $\lambda=0$ they are displaced only when $\bar A$ overtakes them, and $\bar A$ walks through a fixed landscape of barriers; at large $\lambda$ the crowd around $\bar A$ is reshuffled many times between two of its moves. Intuition suggests that this should matter: a quickly refreshed crowd presents a new random neighbour at every attempt, and averaging the rates of $\bar A$ gives the arithmetic value $\sum_j\rho_jr_{Aj}=1.15$, about $30\%$ above $D_A$. Instead, $D_A$ stays at $0.870$ for every $\lambda$, while $D_B$ changes by more than three decades [inset of Fig.~\ref{fig:tests}(a)]. 

\paragraph*{Why the harmonic mean.}
For a frozen crowd the series-resistor picture is exact. With a steady probability current $J$, the tracer crosses object $n$ in both directions at rate $r_{kn}$, so its occupation probability drops by $J/r_{kn}$ across that object: Fick's law becomes Ohm's law, with rates as conductances. That the same holds for a moving crowd is remarkable, because it requires the objects the tracer has overtaken to be a fair sample of the crowd, although slow objects are harder to overtake. The reason is visible in Fig.~\ref{fig:schematic}(b): when $\bar k$ exchanges with a neighbour, the order of all other objects is unchanged, and the crowd's own exchanges only reorder objects on the same side of $\bar k$, since the two objects flanking it can never swap. Reordering resistors in series does not change their total.

\paragraph*{Proof.}
We outline the argument in four steps, Ref.~\cite{SM} gives the details.

\emph{(i) Equilibrium.} Every exchange is undone by another at the same rate, an exchange of $\bar k$ by its exchange back with the same object, now on its other side; hence detailed balance holds with respect to the product measure also in the frame of $\bar k$, and at all times the objects around $\bar k$ are independent with probabilities $\rho_j$.

\emph{(ii) Position in units of resistance.} Let the counter
\begin{equation}
Y_t=\sum_{\text{exchanges of }\bar k}\frac{\pm1}{r_{kj}}
\label{eq:Y}
\end{equation}
increase (decrease) by $1/r_{kj}$ whenever $\bar k$ exchanges rightward (leftward) with a type-$j$ object; it is the position of $\bar k$ on a stretched line where each object has a length equal to its resistance. Rate times increment is one for fast and slow neighbours alike, so $Y_t$ has zero drift in every configuration, and its variance grows at rate $1/r_{kj_+}+1/r_{kj_-}$, with $j_\pm$ the types of the two neighbours, which by (i) averages to $2\langle R\rangle$, $\langle R\rangle=\sum_j\rho_j/r_{kj}$. Hence $\langle Y_t^2\rangle=2\langle R\rangle t$ exactly.

\emph{(iii) Counting.} With $N_j$ the net number of type-$j$ objects crossed by $\bar k$, $X_t=\sum_jN_j$ and $Y_t=\sum_jN_j/r_{kj}$. An object reaches the other side of $\bar k$ only by exchanging with it, so
\begin{equation}
N_j(t)=H_j(t)+Q_j(t)+O(1) ,
\label{eq:counting}
\end{equation}
where $H_j$ counts the type-$j$ objects now between the start and $\bar k$, and $Q_j$ is the net number of type-$j$ objects that crossed the starting bond.

\emph{(iv) Fair sample.} By (i) the $|X_t|$ objects between the start and $\bar k$ are a typical sample of the crowd, whatever selection acted during the motion, so $H_j=\rho_jX_t+O(t^{1/4})$. Since identities are conserved, $Q_j$ is the current of a conserved quantity through a fixed bond, $Q_j=O(t^{1/4})$. Thus $\langle R\rangle X_t=Y_t+o(\sqrt t)$ and $D_k=1/\langle R\rangle$. If $r_{kj}=0$, then $N_j\equiv0$ and Eq.~\eqref{eq:counting} forces $\langle X_t^2\rangle\propto\sqrt t$.

\paragraph*{Exact solution at finite size.}
For a class of crowds the problem can be solved exactly on a ring of $L$ sites. Suppose that any two \emph{unlike} objects of the crowd exchange at a common rate $\alpha$; exchanges of like objects are invisible to the tracer and their rates drop out. The tracer exchanges with object $n$ at an arbitrary rate $r_{kn}$. The class contains the symmetric exclusion process (SEP) with an overtaking tracer ($\alpha=r_{10}$), an impurity in a bath of hopping particles, and a crowd of $L-1$ distinct objects. A linear ansatz for the perturbed eigenvector of the tilted generator solves the problem exactly~\cite{SM}: 
\begin{equation}
D_L=\frac{\alpha}{N}\,\frac{S}{1-S},\qquad S=\sum_{n=1}^{N}\frac{r_{kn}}{N r_{kn}+\alpha} ,
\label{eq:exact}
\end{equation}
which we have checked against exact diagonalization. For a frozen crowd ($\alpha\to0$) it gives the harmonic mean $1/D=N^{-1}\sum_n1/r_{kn}$ at every $L$. For $L\to\infty$ at fixed $\alpha$,
\begin{equation}
D_L=D_k\Big[1+\frac{\alpha}{N}\,\frac{\langle R^2\rangle-\langle R\rangle^2}{\langle R\rangle}+O(N^{-2})\Big],
\label{eq:finiteL}
\end{equation}
with $R=1/r_{kn}$ averaged over the crowd. The crowd's motion enters only at order $1/L$, and Eq.~\eqref{eq:law} is the large-system limit for every crowd speed. The arithmetic mean $\bar r=\sum_j\rho_jr_{kj}$ appears only on a ring whose crowd rearranges completely between two moves of the tracer, $\alpha\gg Lr_{kn}$, because objects are then carried round the ring without being crossed; on an infinite line the harmonic mean holds at every crowd speed. For the SEP without overtaking ($r_{11}=0$), Eq.~\eqref{eq:exact} gives $D_L\simeq r_{10}(1-\rho)/(\rho L)$, the known single-file result on a ring~\cite{vanBeijeren1983}, so one formula spans single file and overtaking at any size.

\begin{figure}[t]
\centering
\includegraphics[width=\columnwidth, height=1.5in]{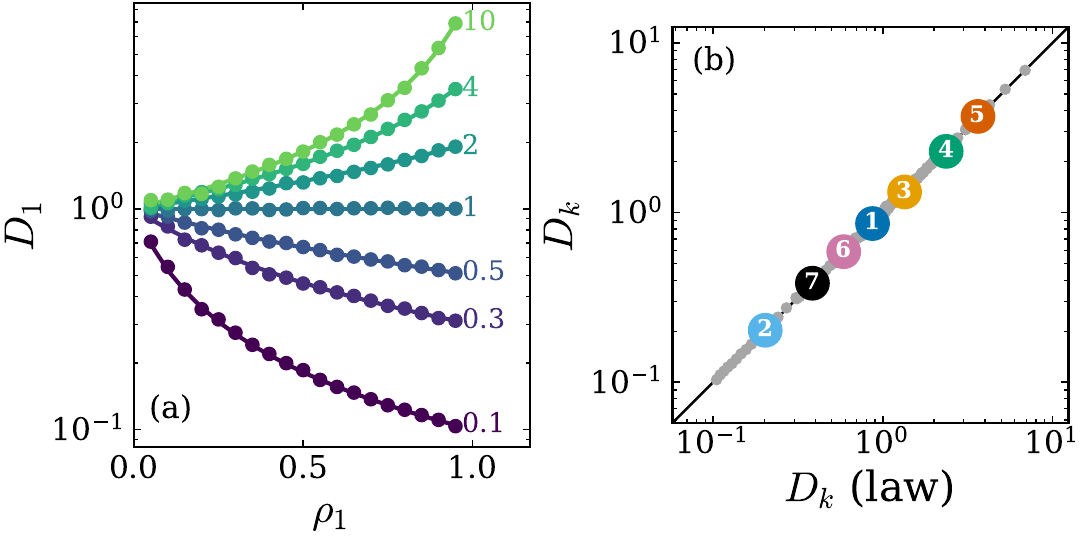}
\caption{(a) One species: $D_1$ vs.\ $\rho_1$ for $r_{11}/r_{10}=0.1$--$10$ (labels; $r_{10}=1$). Lines: Eq.~\eqref{eq:onespecies}. (b) Simulated vs.\ predicted $D_k$ for the data of (a) (gray) and Models 1--7 (defined in Table~S1~\cite{SM}). Error bars are smaller than the symbols.}
\label{fig:lattice}
\end{figure}
\paragraph*{Lattice tests.}
For one species Eq.~\eqref{eq:law} reads
\begin{equation}
D_1=\frac{r_{10}r_{11}}{r_{11}\rho_0+r_{10}\rho_1} ,
\label{eq:onespecies}
\end{equation}
interpolating between free hopping, pure overtaking and single file. It is the $L\to\infty$ limit of Eq.~\eqref{eq:exact}, and kinetic Monte Carlo simulations agree with it over the whole density range and two decades of $r_{11}/r_{10}$ [Fig.~\ref{fig:lattice}(a)]. Figure~\ref{fig:lattice}(b) collects Models 1--7, most of them outside the solvable class, among them partial single file (Model-5, $r_{BB}=0$, where $D_B=0$ but $D_A$ is unaffected) and a frozen crowd (Model-7); in Model-3 the B particles' own rates are thirty times larger, which changes $D_B$ from $0.20$ to $1.34$ but leaves $D_A$ unchanged. All agree with Eq.~\eqref{eq:law}.

\begin{figure}[t]
\centering
\includegraphics[width=\columnwidth, height=1.5in]{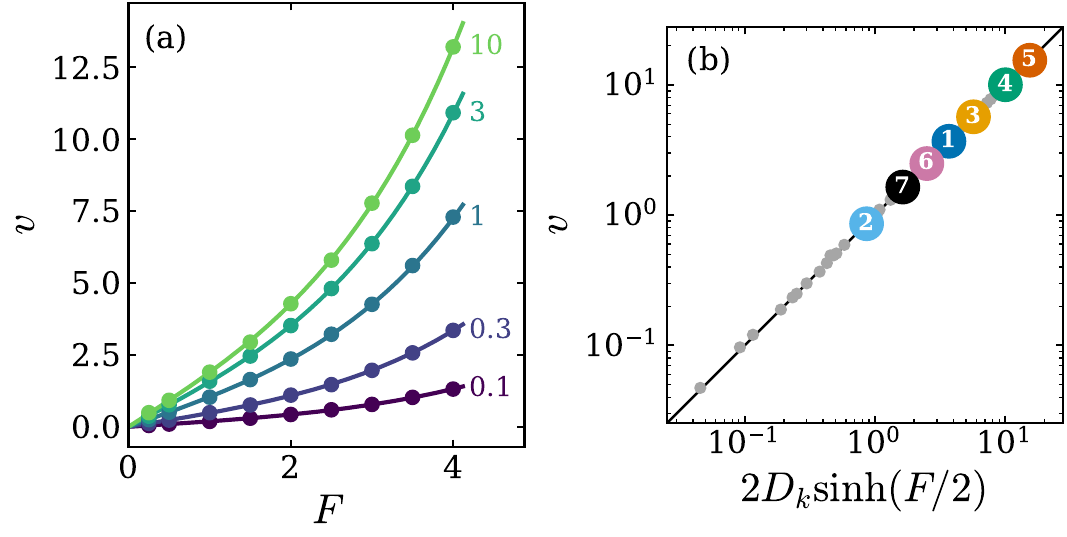}
\caption{Driven tracer. (a) One species, $\rho_1=0.5$: velocity $v$ vs.\ force $F$ for $\lambda=0.1$--$10$ (labels);$\lambda=r_{11}/r_{10}, r_{10}=1$). Lines: Eq.~\eqref{eq:drift} with $D_1$ from Eq.~\eqref{eq:onespecies}. (b) Simulated vs.\ predicted $v$ for the data of (a) (gray) and Models 1--7, for $F=3.$}
\label{fig:drive}
\end{figure}

\paragraph*{Driven tracer.}
The resistance coordinate also gives the response to a force $F$ acting on the tracer alone, which multiplies its exchange rates to the right and to the left by $e^{\pm F/2}$ ($k_BT=1$). Rate times increment of $Y_t$ is now $e^{\pm F/2}$ for every neighbour, so in every configuration $Y_t$ drifts at the rate $2\sinh(F/2)$, however the moving tracer disturbs the crowd. No equilibrium is needed near the tracer, only that its disturbance of the crowd stays localized: the undisturbed crowd ahead then streams towards the tracer at its velocity $v$ and every object must be crossed, so objects of type $j$ are crossed at rate $\rho_jv$ and $d\langle Y_t\rangle/dt=\langle R\rangle v$. Hence
\begin{equation}
v=\frac{2\sinh(F/2)}{\langle R\rangle}=2D_k\sinh(F/2)
\label{eq:drift}
\end{equation}
at any force: the tracer drifts like a free walker with hop rate $D_k$, and a moving crowd again acts as a frozen one~\cite{Derrida1983}. For small $F$, $v=D_kF$, the Einstein relation. Conversely, since the Einstein relation holds in any reversible environment~\cite{LebowitzRost1994}, this short argument yields the law itself. Equation~\eqref{eq:drift} makes the factorized velocity of Ref.~\cite{Cividini2016} exact. Simulations with a single driven tracer agree with it without adjustable parameters, far beyond linear response [Fig.~\ref{fig:drive}].

\paragraph*{Continuous space.}
Consider hard rods on a line. A rod of species $k$ has length $\sigma_k$ and diffuses freely between contacts; the position $x_n$ of rod $n$ obeys
\begin{equation}
\dot x_n=\sqrt{2\Delta_k}\;\zeta_n(t),\qquad \langle\zeta_n(t)\zeta_m(t')\rangle=\delta_{nm}\delta(t-t') ,
\label{eq:langevin}
\end{equation}
where $k$ is the species of rod $n$. At contact, neighbours may exchange places, $\bar k\,j\ra j\,\bar k$, keeping the segment they occupy, so that the tagged rod advances by the length $\sigma_j$ of its partner. If $g$ is the gap between two rods of species $i,j$ and $p(g)$ its probability density, continued to $g<0$ for the exchanged order, the flux through contact is
\begin{equation}
J=\kappa_{ij}\big[p(0^-)-p(0^+)\big] ,
\label{eq:contact}
\end{equation}
with a permeability $\kappa_{ij}=\kappa_{ji}$; $\kappa_{ij}=0$ is single file. The contact condition is symmetric, so all non-overlapping configurations remain equally likely. For point particles, the scaling limit of Eq.~\eqref{eq:law} (lattice spacing $a\to0$ with $\Delta_k=r_{k0}a^2$, $\kappa_{kj}=r_{kj}a$) gives $1/D_k=1/\Delta_k+\sum_jn_j/\kappa_{kj}$, with number densities $n_j$: free flight between contacts, plus one resistance $1/\kappa_{kj}$ per particle crossed. Rods follow from the mapping of Tonks~\cite{Tonks1936,Lebowitz1968}: removing the rod lengths leaves point particles at densities $n_j/(1-\phi)$, with $\phi=\sum_jn_j\sigma_j$ the covered fraction, and the jumps by partner lengths stretch the displacement by $1/(1-\phi)$~\cite{SM}. Hence
\begin{equation}
\frac{1}{D_k}=\frac{(1-\phi)^2}{\Delta_k}+(1-\phi)\sum_j\frac{n_j}{\kappa_{kj}} .
\label{eq:continuum}
\end{equation}
The two powers of $1-\phi$ have different origins, the shorter free volume and the jumps by partner lengths, so that for rods $D_k$ can exceed $\Delta_k$. Brownian dynamics simulations with $\kappa_{ij}$ as input~\cite{SM} confirm Eq.~\eqref{eq:continuum} without adjustable parameters, including the linear dependence on composition at fixed coverage and the insensitivity of $D_A$ to the B rods' own dynamics, down to a frozen crowd [Fig.~\ref{fig:tests}(b)].

\begin{figure}[t]
\centering
\includegraphics[width=\columnwidth, height=1.5in]{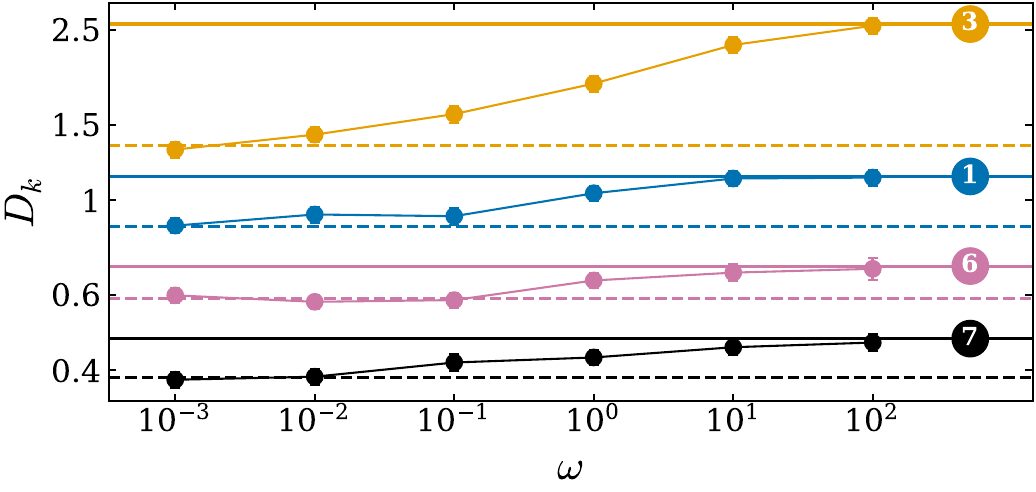}\caption{Changing identities: $D_k$ vs.\ the switching rate $\omega$ of Eq.~\eqref{eq:switch} for Models 1, 3, 6 and 7 defined in Table~S1~\cite{SM}, with a single tracer on a ring of $L=10^3$ sites. Dashed lines: the law, Eq.~\eqref{eq:law}; solid lines: $\omega\to\infty$, Eq.~\eqref{eq:annealed}. In Model-6 A, B and C all switch.}
\label{fig:switch}
\end{figure}

\paragraph*{Changing identities.}
The proof uses the conservation of identities only in the counting step (iii), but there it is essential. Let every particle other than the tracer, including those of the tracer's own species, change its species $j\to i$ ($i\neq j$; $i,j\ge1$), independently of its neighbours, at rate
\begin{equation}
w_{ji}=\omega\,\frac{\rho_i}{\rho_p-\rho_k},\qquad \rho_p=\sum_{j\ge1}\rho_j ,
\label{eq:switch}
\end{equation}
with $\rho_k$ the density of the tracer's species; holes never change. For two species and tracer A this is $A\to B$ at rate $\omega$ and $B\to A$ at rate $\omega\rho_A/\rho_B$. Since $\rho_jw_{ji}=\rho_iw_{ij}$, switching obeys detailed balance with respect to the densities $\rho_j$, and the product measure remains stationary: the tracer always sees the same composition, yet an object can now change type after it has been crossed, and Eq.~\eqref{eq:counting} fails. For $\omega\to0$ the law is recovered. For $\omega\to\infty$ the type of a particle neighbour is renewed many times during each attempt to overtake it, so that all particles act as a single species with the averaged rate $\tilde r_k=\sum_{j\ge1}\rho_jr_{kj}/\rho_p$, $\rho_p=\sum_{j\ge1}\rho_j$, while holes keep their identity. The law for this crowd of holes and particles gives
\begin{equation}
\frac{1}{D_k}=\frac{\rho_0}{r_{k0}}+\frac{\rho_p}{\tilde r_k} ,
\label{eq:annealed}
\end{equation}
a harmonic mean over what is conserved and an arithmetic mean over what is not. Simulations of a single tracer confirm both limits (Fig.~\ref{fig:switch}).

\paragraph*{Scope.}
The law requires exchange rates that depend only on the two objects exchanging, conserved identities, and an undriven, translation-invariant crowd (a force on the tracer alone is allowed); within these it is exact for any number of species, any rates and any density. Interactions with third bodies, quenched disorder or a driven crowd destroy the product steady state itself. Conversely, a non-linear dependence of $1/D$ on composition directly signals interactions beyond pairs.

\paragraph*{Experiments.}
Colloids in microchannels whose width lies between one and two particle diameters~\cite{Wei2000,Lutz2004,Siems2012} overtake each other rarely but measurably, and video microscopy gives all inputs of Eq.~\eqref{eq:continuum}: $\Delta_k$ from free motion and $\kappa_{ij}$ from the overtaking statistics of isolated pairs. For a binary mixture at fixed total density, Eq.~\eqref{eq:law} predicts
\begin{equation}
\frac{1}{D_A(x_B)}=\frac{1-x_B}{D_A^{\rm (A)}}+\frac{x_B}{D_A^{\rm (B)}}
\label{eq:blanc}
\end{equation}
with no adjustable parameter, $x_B$ being the fraction of B (by coverage, for different sizes) and $D_A^{\rm (A,B)}$ the values in pure environments at the same density. A sharper test is to change only the B particles, for example their size or charge, and verify that $D_A$ is unaffected. Measurement times must greatly exceed the slowest overtaking time, or $D$ is overestimated. The same holds for molecular mixtures in nanopores~\cite{Hahn1996}. Since Eq.~\eqref{eq:blanc} is monotonic in $x_B$, a minimum of the mobility at intermediate composition, as in the anomalous mole-fraction effect of ion channels~\cite{Hille2001}, points to interactions beyond pair-local overtaking.
\paragraph*{Conclusion.}
Every object on a one-dimensional line is a resistor that a tagged particle crosses once, and nothing else matters: how fast the crowd moves, or whether it moves at all, has no effect. The result rests on a single observation, that the tracer's position measured in units of resistance is carried by the objects and blind to their rearrangement. The resistance coordinate gives the drift of a driven tracer at any force. What the law does need is that objects keep their identity; when they change it quickly, the harmonic mean is replaced by Eq.~\eqref{eq:annealed}. More than a century after Blanc's rule for dilute gases, the same harmonic form emerges as an exact result in the most crowded limit. It provides parameter-free predictions for transport in narrow channels and a diagnostic for interactions beyond pairs. Run-and-tumble particles, whose tumbles are changes of identity that are slow on hydrodynamic scales~\cite{TailleurCates2008,KourbaneHoussene2018}, are a natural next application, which we develop elsewhere.

\bibliography{refs}
\end{document}


\setcounter{secnumdepth}{3}

\title{Supplemental Material for\\ ``A moving crowd is no better than a frozen one: exact tracer diffusion with overtaking in one dimension''}

\author{P. K. Mohanty}\thanks{pkmohanty@iiserkol.ac.in}
\affiliation{Department of Physical Sciences, Indian Institute of Science Education and Research Kolkata, Mohanpur, 741246, India.}
\affiliation{Yukawa Institute for Theoretical Physics, Kyoto University, Sakyo-ku, Kyoto, Japan.}
\maketitle

\tableofcontents

\section{Model and the crowd seen from the tracer}
\label{sec:model}

\emph{Model.} A ring of $L$ sites carries one object per site. An object has a type $i\in\{0,1,\dots,S\}$; type $0$ is a hole and types $1,\dots,S$ are particle species, called A, B, C in the mixtures of Models 1--7 (Table~\ref{tab:models}). Neighbouring objects of types $i$ and $j$ exchange places at rate $r_{ij}=r_{ji}\ge0$, which depends on the two types only, with $r_{ij}\le r_{\max}<\infty$. Types never change, so the number $N_j=\rho_jL$ of objects of each type is conserved. The number of types is arbitrary: in the extreme case every object has its own type and $r_{ij}$ is any symmetric table.

A tagged particle $\bar k$ of species $k$ exchanges with a neighbour of type $j$ at rate $r_{kj}$, $\bar k\,j\ra j\,\bar k$. Its unwrapped displacement is $X_t$, $X_0=0$. The claim of the main text is $D_k=\lim_{t\to\infty}\langle X_t^2\rangle/2t=1/\langle R\rangle$, with
\begin{equation}
R_j=\frac{1}{r_{kj}},\qquad \langle R\rangle=\sum_{j=0}^{S}\rho_jR_j .
\label{eq:SR}
\end{equation}
We write $R_{\max}=\max_jR_j$ and $R_{\min}=1/r_{\max}$.

\emph{Resistances.} We call $R_j=1/r_{kj}$ the \emph{resistance} of a type-$j$ object. The name is literal: if the crowd is frozen, the steady probability current across object $n$ is $J=r_{kn}(P_{\rm left}-P_{\rm right})$, so $r_{kn}$ is a conductance and $R_n$ a resistance in the sense of Ohm's law, and the resistances of successive objects add in series (Sec.~\ref{sec:frozen}). Equivalently, $R_j$ is the length that a type-$j$ object occupies on a stretched line made of a wire of unit resistivity; distances along this line are resistances. The coordinate $Y_t$ of Sec.~\ref{sec:derivation} is the position of the tracer on this line.

\emph{The crowd seen from the tracer.} We describe the system in the frame of $\bar k$. Positions relative to the tracer are denoted by $q$, and $\xi_q$ is the object at position $q$. On the infinite line $q\in\mathbb Z\setminus\{0\}$, with $q>0$ to the right; on a ring of $L$ sites we count $q=1,\dots,N$, $N=L-1$, to the right of the tracer, so that $q=N$ is its left neighbour. A configuration is the sequence $x=(\xi_q)$. There are three kinds of moves:
(i) two other objects on adjacent positions $q$, $q+1$ exchange, $\xi_q\leftrightarrow\xi_{q+1}$, at their rate $r_{\xi_q\xi_{q+1}}$;
(ii) the tracer exchanges with its right neighbour $\xi_1$ at rate $r_{k\xi_1}$ and advances by one site; that object moves to the tracer's left and the whole sequence shifts by one position;
(iii) the reverse, an exchange with the left neighbour, at its rate, moving the tracer back by one site.
The two neighbours of the tracer are never adjacent to each other, so they cannot exchange: an object reaches the other side of $\bar k$ only by exchanging with it.

Every move $x\to y$ has a reverse $y\to x$ at the same rate, $w_{x\to y}=w_{y\to x}$. For the moves (i) this is the symmetry of the rates. For a move (ii) the reverse is the exchange of the tracer with the same object, which is now its left neighbour, at the same rate $r_{k\xi_1}$. Hence the uniform measure obeys detailed balance in the frame of the tracer and is stationary: on a ring all $\mathcal N$ configurations are equally likely, $\pi(x)=1/\mathcal N$, with $\mathcal N=N!$ if all objects are distinct (fewer if some are identical), and for $L\to\infty$ the types $\xi_q$ are independent with probabilities $\rho_j$ (product measure $\nu$). If the crowd starts in this measure it remains in it \emph{at every time}, whatever the rates of the other objects.

Two functions of the configuration recur. The mean velocity of the tracer is
\begin{equation}
v(x)=r_{k\xi_{1}}-r_{k\xi_{-1}},
\label{eq:Sv}
\end{equation}
the difference of its exchange rates with its right and left neighbours ($\xi_{-1}\equiv\xi_N$ on the ring). Because each neighbour is a random member of the crowd, $\langle v\rangle=0$, the mean total jump rate is $\langle r_{k\xi_1}+r_{k\xi_{-1}}\rangle=2\bar r$, with $\bar r=\sum_j\rho_jr_{kj}$ the arithmetic mean of the tracer's rates, and the mean resistance of the two neighbours is $\langle R_{\xi_1}+R_{\xi_{-1}}\rangle=2\langle R\rangle$. Here and below $\langle f\rangle$ is the stationary average of a function $f$ of the configuration.

\section{Exact solution at finite size}
\label{sec:exact}

\centerline{\bf A. Tilted matrix and the diffusion coefficient}
\vspace*{.3cm}

We work on a ring of $L$ sites, in the frame of the tracer (Sec.~\ref{sec:model}): a configuration $x$ is the sequence of the $N=L-1$ other objects, $\pi(x)=\pi=1/\mathcal N$ is a constant, and moves $x\to y$ occur at symmetric rates $w_{x\to y}$. A move displaces the tracer by $d_{x\to y}=+1$ or $-1$ if the tracer exchanges to the right or to the left, and $d_{x\to y}=0$ if two other objects exchange; hence $d_{x\to y}^2=1$ for the tracer's jumps and $0$ otherwise.

To follow the displacement, let $P_t(x,X)$ be the probability that the crowd is in configuration $x$ and the tracer has moved by $X$, and form the vector $|G_t\rangle$ with components
\begin{equation}
G_t(x)=\sum_X e^{sX}P_t(x,X) .
\end{equation}
It obeys the linear equation $\partial_t|G_t\rangle=W(s)|G_t\rangle$ with the $\mathcal N\times\mathcal N$ \emph{tilted matrix}
\begin{equation}
W(s)_{yx}=w_{x\to y}\,e^{s\,d_{x\to y}}\quad(y\neq x),\qquad W(s)_{xx}=-\sum_{y}w_{x\to y} .
\label{eq:Stilted}
\end{equation}
At $s=0$ this is the ordinary rate matrix $W_0$. Its columns sum to zero, so the row vector $\langle1|=(1,1,\dots,1)$ is a left null vector, $\langle1|W_0=0$, and the stationary state $|\pi\rangle$ is a right null vector, $W_0|\pi\rangle=0$. The factor $e^{\pm s}$ marks every jump of the tracer. Summing over configurations, $\langle e^{sX_t}\rangle=\langle1|G_t\rangle$, which for $t\to\infty$ is dominated by the largest eigenvalue $\Lambda(s)$ of $W(s)$:
\begin{equation}
\langle e^{sX_t}\rangle\asymp e^{t\Lambda(s)} .
\end{equation}
$\Lambda(s)$ is the scaled cumulant generating function: every cumulant of $X_t$ grows linearly in $t$, $\langle X_t^2\rangle\simeq t\Lambda''(0)$, and $D_L=\Lambda''(0)/2$.\\

\centerline{\bf B. Perturbation theory in $s$}
\vspace*{.3cm}

Expanding $e^{sd}=1+sd+\tfrac12s^2d^2+\dots$ gives $W(s)=W_0+sW_1+\tfrac12s^2W_2+\dots$, where $W_1$ and $W_2$ contain only the tracer's jumps,
\begin{equation}
(W_1)_{yx}=w_{x\to y}\,d_{x\to y},\qquad (W_2)_{yx}=w_{x\to y}\,d_{x\to y}^2 .
\end{equation}
We expand the right eigenvector and the eigenvalue,
\begin{equation}
|p(s)\rangle=|\pi\rangle+s|p_1\rangle+s^2|p_2\rangle+\dots,\qquad \Lambda(s)=s\Lambda_1+s^2\Lambda_2+\dots ,
\end{equation}
with the normalization $\langle1|p_1\rangle=\langle1|p_2\rangle=0$, and project each order on $\langle1|$.

\emph{First order:} $W_0|p_1\rangle+W_1|\pi\rangle=\Lambda_1|\pi\rangle$. Projecting, $\Lambda_1=\langle1|W_1|\pi\rangle=\langle v\rangle=0$, since $\sum_yw_{x\to y}d_{x\to y}=v(x)$ is the velocity~\eqref{eq:Sv}. Hence $|p_1\rangle$ solves the linear equation
\begin{equation}
W_0|p_1\rangle=-W_1|\pi\rangle .
\label{eq:Sp1}
\end{equation}

\emph{Second order:} $W_0|p_2\rangle+W_1|p_1\rangle+\tfrac12W_2|\pi\rangle=\Lambda_2|\pi\rangle$. Projecting removes $|p_2\rangle$, and since $D_L=\Lambda''(0)/2=\Lambda_2$,
\begin{equation}
D_L=\tfrac12\langle1|W_2|\pi\rangle+\langle1|W_1|p_1\rangle .
\label{eq:SDvec}
\end{equation}
Because $d^2_{x\to y}=1$ for the tracer's jumps, $\langle1|W_2|\pi\rangle=\langle r_{k\xi_1}+r_{k\xi_{-1}}\rangle=2\bar r$ is the tracer's mean total jump rate (Sec.~\ref{sec:model}), and the first term of Eq.~\eqref{eq:SDvec} is $\bar r$, the short-time diffusion coefficient. The second term is the correction from correlated jumps. Equations~\eqref{eq:Sp1} and~\eqref{eq:SDvec} are what we evaluate numerically, by one sparse linear solve.

\emph{In components.} Since $w_{x\to y}=w_{y\to x}$, and the reverse of a move displaces the tracer the other way, $d_{y\to x}=-d_{x\to y}$, the component $x$ of $W_0|p_1\rangle$ is $\sum_yw_{x\to y}[p_1(y)-p_1(x)]$ and that of $-W_1|\pi\rangle$ is $\pi\,v(x)$. The row vector $\langle1|W_1$ has components $v(x)$. Equations~\eqref{eq:Sp1} and~\eqref{eq:SDvec} thus read
\begin{equation}
\sum_yw_{x\to y}\,[p_1(y)-p_1(x)]=\pi\,v(x),
\label{eq:Sp1comp}
\end{equation}
\begin{equation}
D_L=\bar r+\sum_xv(x)\,p_1(x) .
\label{eq:SDcomp}
\end{equation}
Equation~\eqref{eq:Sp1comp} is a balance equation on the graph whose vertices are the configurations and whose links are single moves, driven by the tracer's velocity; $p_1$ is defined up to an additive constant, which drops out of Eq.~\eqref{eq:SDcomp} because $\langle v\rangle=0$. Equation~\eqref{eq:SDcomp} is equivalent to the Green--Kubo formula, and $-p_1/\pi$ is the corrector of the mathematical literature~\cite{KipnisVaradhan1986,Biskup2011}. Below we solve Eq.~\eqref{eq:Sp1comp} explicitly in two cases.\\

\centerline{\bf C. Frozen crowd: Ohm's law}
\label{sec:frozen}
\vspace*{.3cm}

The frozen crowd is the random-barrier problem, solved for arbitrary rates by Derrida~\cite{Derrida1983} (see also Ref.~\cite{Alexander1981}); we rederive it because it checks Eq.~\eqref{eq:Sp1comp} and shows its content as Ohm's law.
If the other objects never exchange among themselves, their cyclic order is fixed; only the $N$ rotations of it are visited, $\pi=1/N$, and the tracer performs a random walk on a ring of $N$ gaps. Label the gaps so that in gap $n$ the tracer has object $n$ on its right and object $n-1$ on its left; it crosses object $n$ at rate $r_n\equiv r_{kn}$ in either direction, and $v_n=r_n-r_{n-1}$. Equation~\eqref{eq:Sp1comp} reads
\begin{equation}
r_n(p_{n+1}-p_n)-r_{n-1}(p_n-p_{n-1})=\pi\,(r_n-r_{n-1}),
\end{equation}
so $J\equiv r_n[\pi-(p_{n+1}-p_n)]$ takes the same value for every $n$. Hence $p_{n+1}-p_n=\pi-J/r_n$, and periodicity, $\sum_n(p_{n+1}-p_n)=0$, gives $J=1/\sum_nr_n^{-1}$. In Eq.~\eqref{eq:SDcomp}, $\sum_nv_np_n=-\sum_nr_n(p_{n+1}-p_n)=-\bar r+NJ$, so that
\begin{equation}
D_L=\frac{N}{\sum_{n=1}^{N}1/r_n}
\label{eq:Sfrozen}
\end{equation}
exactly, at every $L$. This is the random-barrier law~\cite{Alexander1981,Derrida1983}. 
The calculation is Ohm's law for resistors in series: $J$ plays the role of a current, the same through every object, the step of $p_1$ across object $n$ contains $J/r_n$, and the resistances $1/r_n$ add.\\

\centerline{\bf D. Crowd with a uniform exchange rate}
\vspace*{.3cm}

Now let any two \emph{unlike} objects of the crowd exchange at a common rate $\alpha$. The ring is completely filled: it carries the tracer and $N=L-1$ other objects, holes included, each counted as an object. We label the other objects once and for all by $n=1,\dots,N$; object $n$ keeps its label as it moves and is crossed by the tracer at rate $r_n\equiv r_{kn}$. The positions $q=1,\dots,N$ are counted to the right of the tracer, so that positions $1$ and $N$ are its right and left neighbours, and $\xi_q$ denotes the label of the object at position $q$. A configuration is the sequence $x=(\xi_1,\xi_2,\dots,\xi_N)$. There are three kinds of moves. (i) The objects at positions $q$ and $q+1$, $q=1,\dots,N-1$, exchange at rate $\alpha$, $\xi_q\leftrightarrow\xi_{q+1}$. There is no such move between positions $N$ and $1$, which are separated by the tracer. (ii) The tracer exchanges with its right neighbour at rate $r_{\xi_1}$ and advances, $d=+1$; the sequence becomes $(\xi_2,\dots,\xi_N,\xi_1)$. (iii) The reverse: the tracer exchanges with its left neighbour at rate $r_{\xi_N}$, $d=-1$, and the sequence becomes $(\xi_N,\xi_1,\dots,\xi_{N-1})$. The velocity is simply
\begin{equation}
v(x)=r_{\xi_1}-r_{\xi_N} .
\end{equation}

We try $p_1$ linear in the positions, each position weighted by a coefficient $b_n$ of the object that occupies it,
\begin{equation}
p_1(x)=\pi\sum_{q=1}^{N}q\,b_{\xi_q},\qquad B=\sum_n b_n .
\end{equation}
In a move (i) the object $\xi_q$ moves up and $\xi_{q+1}$ moves down by one position, so the sum changes by $b_{\xi_q}-b_{\xi_{q+1}}$. Summed over $q=1,\dots,N-1$, all at the same rate $\alpha$, these differences telescope to $\alpha(b_{\xi_1}-b_{\xi_N})$. Exchanges of like objects, which have equal $b$, change nothing, so their rates are irrelevant. In a move (ii) the object $\xi_1$ goes from position $1$ to $N$ and all others move down by one, so the sum changes by $N b_{\xi_1}-B$; in a move (iii) it changes by $-(Nb_{\xi_N}-B)$. The left-hand side of Eq.~\eqref{eq:Sp1comp} is therefore $\pi[g(\xi_1)-g(\xi_N)]$, with
\begin{equation}
g(n)=r_n(Nb_n-B)+\alpha b_n.
\end{equation}
Comparing with the right-hand side, $\pi v(x)=\pi(r_{\xi_1}-r_{\xi_N})$, we see that $g(n)=r_n$  for every object, that is, $b_n(Nr_n+\alpha)=r_n(1+B)$. Summing over $n$, $B=(1+B)S$, with
\begin{equation}
S=\sum_{n=1}^{N}\frac{r_n}{Nr_n+\alpha} ,\qquad B=\frac{S}{1-S},\qquad b_n=\frac{r_n}{(1-S)(Nr_n+\alpha)} .
\end{equation}
To evaluate Eq.~\eqref{eq:SDcomp}, note that each object is the right neighbour, $\xi_1=n$, with probability $1/N$, and the other objects are then uniformly distributed over positions $2,\dots,N$, at mean position $(N+2)/2$; likewise, when $\xi_N=n$ the others are at mean position $N/2$. Hence
\begin{equation}
\sum_xv(x)\,p_1(x)=\frac1N\sum_nr_n\Big[b_n+(B-b_n)\tfrac{N+2}{2}-Nb_n-(B-b_n)\tfrac N2\Big]=\frac1N\sum_nr_n(B-Nb_n) .
\end{equation}
With $Nr_nb_n=r_n(1+B)-\alpha b_n$ this equals $-\bar r+\alpha B/N$, and Eq.~\eqref{eq:SDcomp} gives
\begin{equation}
D_L=\frac{\alpha B}{N}=\frac{\alpha}{N}\,\frac{S}{1-S} .
\label{eq:Sexact}
\end{equation}

\noindent In the following we discuss some special cases.\\

 \noindent\underline{$\bullet$ \textbf{Slow crowd.}} \\We now examine Eq.~\eqref{eq:Sexact} for a slow crowd  ($\alpha\to0$)  and/or for a large ring ($N\to\infty$); both follow from  expansion of $S$ about  $\frac{\alpha}{N}.$ With $R_n=1/r_n$,
\begin{equation}
S=\frac1N\sum_{n=1}^{N}\frac{1}{1+\frac\alpha N R_n}=1-\frac{\alpha}{N}\langle R\rangle+\Big(\frac{\alpha}{N}\Big)^2\langle R^2\rangle-\dots
\end{equation}
Here, $\langle R^k\rangle=N^{-1}\sum_nR_n^k$ is the average over the objects of the ring, which for $L\to\infty$ becomes $\sum_j\rho_jR_j^k$. Further, to the leading order in  $\frac{\alpha}{N},$   Eq.  \eqref{eq:Sexact} results in,  
\begin{equation}
D_L=\frac{1}{\langle R\rangle}\,\frac{1-(\alpha/N)\langle R\rangle+\dots}{1-(\alpha/N)\langle R^2\rangle/\langle R\rangle+\dots}
=\frac{1}{\langle R\rangle}\Big[1+\frac{\alpha}{N}\,\frac{\langle R^2\rangle-\langle R\rangle^2}{\langle R\rangle}+O(N^{-2})\Big].
\label{eq:Sexpand}
\end{equation}
 Thus  when  $\alpha\to0$  for any  fixed $N$  or  when  $N\to\infty$  for  a fixed $\alpha$ we recover $D_L\simeq1/\langle R\rangle=N/\sum_n r_n^{-1}.$ 
 
In the opposite limit, $\alpha\gg Nr_n$,   however, $S\simeq\sum_nr_n/\alpha\to0$ and $D_L\to N^{-1}\sum_nr_n=\bar r$.  On a ring, a moving crowd can carry an object all the way round, so that it reaches the other side of the tracer without being crossed; this is the origin of the correction, and it has no counterpart on an infinite line. Only when the crowd rearranges the entire ring between two moves of the tracer, $\alpha\gg Nr_n$, does Eq.~\eqref{eq:Sexact} approach the arithmetic mean $\bar r$.\\

\noindent\underline{$\bullet$ \textbf{SEP with a tracer.}}\\
Consider the symmetric exclusion process (SEP) on a ring of $L$ sites with $N+1$ particles, one of them being the tracer, and $L-N-1$ holes. A particle, including the tracer, hops into a neighbouring hole, to the right or to the left, at rate $r_{10}$. In addition, the tracer can overtake the other particles, at rate $r_{11}$. The crowd of $L-1$ objects then has $\alpha=r_{10}$, and with $L-1$ in place of $N$ in Eq.~\eqref{eq:Sexact},
\begin{equation}
S=\frac{L-N-1}{L}+\frac{Nr_{11}}{(L-1)r_{11}+r_{10}} ,\qquad D_L=\frac{r_{10}}{L-1}\,\frac{[(L-1)^2+N]\,r_{11}+(L-N-1)\,r_{10}}{(L-N-1)\,r_{11}+(N+1)\,r_{10}} .
\end{equation}
For $L\to\infty$ at density $\rho=(N+1)/L$ this gives the one-species law of the main text, $1/D=(1-\rho)/r_{10}+\rho/r_{11}$, with the correction~\eqref{eq:Sexpand}. For $r_{11}=0$ it gives $D_L=r_{10}(L-N-1)/[(L-1)(N+1)]\simeq r_{10}(1-\rho)/(\rho L)$, the tracer diffusion coefficient of the SEP on a ring~\cite{vanBeijeren1983}.\\

\noindent\underline{$\bullet$ \textbf{Impurity in a bath.}}\\
The tracer is now a different particle, A, among $N$ bath particles B and $L-N-1$ holes on a ring of $L$ sites. The bath particles hop into holes at rate $r_{B0}$ (their mutual exchange rate is irrelevant), so $\alpha=r_{B0}$; the tracer hops into holes at its own rate $r_{A0}$ and overtakes bath particles at rate $r_{AB}$. With $L-1$ in place of $N$ in Eq.~\eqref{eq:Sexact},
\begin{equation}
S=\frac{(L-N-1)\,r_{A0}}{(L-1)\,r_{A0}+r_{B0}}+\frac{N\,r_{AB}}{(L-1)\,r_{AB}+r_{B0}} ,\qquad D_L=\frac{r_{B0}}{L-1}\,\frac{S}{1-S} ,
\end{equation}
and for $L\to\infty$ at bath density $\rho=N/L$, $1/D=(1-\rho)/r_{A0}+\rho/r_{AB}$. The SEP with a tracer is the case $r_{A0}=r_{B0}$.\\

\noindent\underline{$\bullet$ \textbf{Distinct objects.}}\\
If every object of the crowd is distinct, all crowd pairs are unlike and exchange at rate $\alpha$, while the tracer's rates $r_n$ are arbitrary; Eq.~\eqref{eq:Sexact} applies as it stands. With the $r_n$ drawn independently from a distribution, this is a tracer in a polydisperse crowd with continuously distributed rates, the case covered by remark (ii) of Sec.~\ref{sec:derivation}, and Eq.~\eqref{eq:Sexpand} gives the law with $\langle R\rangle$ the mean resistance over that distribution.

\section{Derivation of the law on the infinite line}
\label{sec:derivation}

We now derive $D_k=1/\langle R\rangle$ for $L\to\infty$ and arbitrary rates, outside the solvable class of Sec.~\ref{sec:exact}. The main text outlines the argument in four steps. Step (i), the equilibrium of the crowd seen from the tracer at every time, is shown in Sec.~\ref{sec:model}; here we give steps (ii)--(iv) in detail. Steps (ii) and (iii) are exact identities; step (iv) estimates two error terms. Throughout, $L\to\infty$ at fixed $t$ (by finite propagation speed this is equivalent to working on $\mathbb Z$), and the crowd starts in the product measure $\nu$, in which it remains at every time (Sec.~\ref{sec:model}).\\

\noindent\underline{{\bf Step (ii):} Position in units of resistance.}

Define the counter
\begin{equation}
Y_t=\sum_{\text{exchanges of }\bar k\text{ in }[0,t]}\pm R_j ,
\label{eq:SY}
\end{equation}
with sign $+$ ($-$) for an exchange moving $\bar k$ to the right (left), $j$ being the type exchanged. It is the position of $\bar k$ on the stretched line of Sec.~\ref{sec:model}, on which every object occupies a length equal to its resistance. If the right and left neighbours have types $j$ and $j'$, $Y$ increases by $R_j$ at rate $r_{kj}$ and decreases by $R_{j'}$ at rate $r_{kj'}$, so its drift is $r_{kj}R_j-r_{kj'}R_{j'}=0$ in every configuration: $Y_t$ is a martingale. A slow object is crossed rarely but each crossing counts for much; a fast object is crossed often but each crossing counts little. Its quadratic variation grows at rate $R_j+R_{j'}$, whose average is $2\langle R\rangle$ at every time (Sec.~\ref{sec:model}), so
\begin{equation}
\langle Y_t^2\rangle=2\langle R\rangle\,t
\label{eq:SYvar}
\end{equation}
exactly. Two further properties make $Y$ special: it changes only when $\bar k$ itself moves, so the crowd's rearrangements leave it unchanged, and a back-and-forth crossing of the same object contributes $+R_j-R_j=0$.\\

\noindent\underline{{\bf Step (iii):} A counting identity.}

Let $N_j(t)$ be the net number of type-$j$ objects crossed by $\bar k$: an exchange of $\bar k$ with its right neighbour, which moves that object to the left of $\bar k$, counts $+1$, and an exchange with its left neighbour counts $-1$. Every move of $\bar k$ is such an exchange and displaces it by the same $\pm1$, so
\begin{equation}
X_t=\sum_jN_j(t),\qquad Y_t=\sum_jR_jN_j(t).
\label{eq:SXY}
\end{equation}
If the crossed objects were a fair sample of the crowd, $N_j\simeq\rho_jX_t$, then $Y_t\simeq\langle R\rangle X_t$ and Eq.~\eqref{eq:SYvar} would give the law. For a frozen crowd this is clear: every object crossed by $\bar k$ stays where it was left, in the stretch between the starting point and the present position of $\bar k$, so $N_j$ equals the number $H_j$ of type-$j$ objects in that stretch, a typical sample of the crowd. In a moving crowd, crossed objects can leave the stretch and others can enter it, but only through its fixed end, the starting bond: at the other end an object can enter or leave only by exchanging with $\bar k$, which is counted in $N_j$. The stretch is empty at $t=0$, so

\begin{equation}
N_j(t)=H_j(t)+Q_j(t)+\epsilon_j(t),\qquad \sum_j|\epsilon_j(t)|\le2,
\label{eq:Scount}
\end{equation}
where $H_j(t)$ is the number of type-$j$ objects now in the stretch (with the sign of $X_t$) and $Q_j(t)$ is the net number of type-$j$ objects that have left it through the starting bond; the boundary terms $\epsilon_j$ come only from the objects on the two end sites of the stretch, so their sum over all types is bounded however many types there are in the system. In deriving Eq.~\eqref{eq:Scount} we have used only the assumptions that (a) the identities of objects are conserved and (b) an object can be on the other side of $\bar k$ only by exchanging with it. Assumption (a) cannot be dropped (Sec.~\ref{sec:validity}).\\

\noindent\underline{{\bf Step (iv):} The crossed objects are a fair sample.}

It remains to show that $\langle R\rangle X_t-Y_t$ grows more slowly than $\sqrt t$. Inserting Eq.~\eqref{eq:Scount} into $Y_t=\sum_jR_jN_j$ gives $Y_t=\sum_jR_jH_j+\tilde Q_t+O(1)$, with $\tilde Q_t=\sum_jR_jQ_j$. The first term is the total resistance of the objects in the stretch. Writing it as $\langle R\rangle\sum_jH_j+S(t)$, where $S(t)$ is the sum of $R_{\xi_q(t)}-\langle R\rangle$ over the sites of the stretch (with the sign of $X_t$), and using $\sum_jH_j=X_t+O(1)$, since the stretch has $|X_t|$ sites,
\begin{equation}
Y_t=\langle R\rangle X_t+\tilde Q_t+S(t)+O(1) .
\label{eq:Sfinal}
\end{equation}
The two error terms correspond to the two ways in which the crossed objects could fail to be a fair sample: objects passing through the fixed end of the stretch ($\tilde Q_t$), and a stretch whose composition deviates from the average ($S$). Both are of order $t^{1/4}$.

\emph{Estimate A: few objects pass through the fixed end.} $\tilde Q_t$ is the net resistance carried by the crowd's own motion through a fixed bond. The crowd is in equilibrium, its objects are conserved and spread diffusively, and the net flow through a fixed bond is set by the equilibrium fluctuation of the content of a region of one diffusion length, $\sqrt t$, around it; hence $\tilde Q_t\sim(\sqrt t)^{1/2}=t^{1/4}$.

\emph{Estimate B: the stretch is a fair sample.} At every time the objects behind the tracer are independent with probabilities $\rho_j$ (Sec.~\ref{sec:model}), so a stretch of $n$ of them deviates from the average resistance $n\langle R\rangle$ by about $\sqrt n$; with $|X_t|\sim\sqrt t$, $S\sim t^{1/4}$. The length of the stretch is random and may depend on the types, for instance if the tracer tends to stop in front of a slow object, but this does not matter: the deviation of a sum of independent terms is small for all lengths at once.

Both estimates can be turned into rigorous bounds with standard tools for reversible processes, a variance bound for additive functionals~\cite{KipnisVaradhan1986} for $\tilde Q_t$ and a maximal inequality for $S$; we do not pursue this here. The law is supported independently by the exact solution of Sec.~\ref{sec:exact}, by the driven tracer combined with the Einstein relation (Sec.~\ref{sec:einstein}), and by the simulations.\\

\noindent\underline{\bf{Result.}}

Since both error terms in Eq.~\eqref{eq:Sfinal} are small compared with $Y_t\sim\sqrt t$, $X_t=Y_t/\langle R\rangle$ to leading order, and with Eq.~\eqref{eq:SYvar}
\begin{equation}
D_k=\lim_{t\to\infty}\frac{\langle X_t^2\rangle}{2t}=\frac{1}{\langle R\rangle} .
\label{eq:Slaw}
\end{equation}
Simulations show that the approach to this limit is $\propto t^{-1/2}$. If $r_{kj^*}=0$ for a type with $\rho_{j^*}>0$, then $N_{j^*}\equiv0$, Eq.~\eqref{eq:Scount} gives $\rho_{j^*}X_t=-Q_{j^*}-S_{j^*}+O(1)$, with $S_{j^*}$ the deviation of the number of type-$j^*$ objects in the stretch from $\rho_{j^*}X_t$, and the same estimates give $X_t\sim t^{1/4}$, $\langle X_t^2\rangle\propto\sqrt t$: single file.

Four remarks. (i) The martingale central limit theorem gives $Y_t/\sqrt t\Rightarrow\mathcal N(0,2\langle R\rangle)$, and by Eq.~\eqref{eq:Sfinal} $X_t/\sqrt t$ is Gaussian with variance $2/\langle R\rangle$. (ii) The derivation uses the types only through their resistances and the independence of the objects in equilibrium, so it applies to any number of types, including continuously distributed rates bounded above and away from zero; writing $Y_t=\sum_nR_nm_n(t)$ with $m_n\in\{-1,0,1\}$ the net crossing of object $n$ gives the second form of Eq.~(3) of the main text. (iii) For an isolated impurity ($\rho_k\to0$) the crowd around the tracer is still in equilibrium and the estimates are unchanged; in the solvable class the exact solution of Sec.~\ref{sec:exact} confirms the law for this case. 
(iv) In the general theory the tracer diffusion coefficient is given by a variational formula, because the corrector, the function of the environment that turns the tracer's displacement into a martingale, is unknown~\cite{KipnisVaradhan1986,Spohn1991}. Here it is explicit: $Y_t-X_t$ is a function of the crossings alone, and $Y_t$ is a martingale for any motion of the crowd, so the variational problem never has to be solved.
\section{Driven tracer}
\label{sec:einstein}

Let a force $F$ act on the tracer alone: its exchanges to the right occur at rates $r_{kj}e^{F/2}$ and those to the left at $r_{kj}e^{-F/2}$ ($k_BT=1$, unit lattice spacing). The rates of the other objects are unchanged.

\emph{Exact drift of the resistance coordinate.} If the right and left neighbours of the tracer have types $j$ and $j'$, the counter $Y_t$ of Eq.~\eqref{eq:SY} increases by $R_j$ at rate $r_{kj}e^{F/2}$ and decreases by $R_{j'}$ at rate $r_{kj'}e^{-F/2}$, so its drift is
\begin{equation}
r_{kj}e^{F/2}R_j-r_{kj'}e^{-F/2}R_{j'}=2\sinh(F/2)
\end{equation}
in every configuration. Hence $\langle Y_t\rangle=2\sinh(F/2)\,t$ exactly, for any force, any initial state and however strongly the driven tracer disturbs the crowd.

\emph{Fair crossing.} Suppose that the tracer reaches a steady velocity $v$ and that the disturbance of the crowd is localized: far from the tracer the crowd is in its undriven state, with densities $\rho_j$ and no mean current. In the frame of the tracer the state is stationary, and since the objects of each type are conserved, the mean current of type-$j$ objects is the same through every bond. Far ahead of the tracer this current is $-\rho_jv$, the undisturbed crowd streaming past. Across the tracer it is minus the net rate at which type-$j$ objects are crossed. Therefore $N_j(t)/t\to\rho_jv$, the tracer crosses each type in proportion to its density, and $d\langle Y_t\rangle/dt=\sum_jR_j\rho_jv=\langle R\rangle v$. Comparing with the exact drift,
\begin{equation}
v=\frac{2\sinh(F/2)}{\langle R\rangle}=2D_k\sinh(F/2) .
\label{eq:Sdrift}
\end{equation}
Only the mean numbers of crossings enter, to order $t$, so none of the estimates of Sec.~\ref{sec:derivation} is needed. At any force the tracer drifts as a free random walker with hop rate $D_k$.

Unlike Sec.~\ref{sec:derivation}, this argument does not use the equilibrium state of the crowd: near the driven tracer the crowd is out of equilibrium and correlated, and only the conservation of each type and an undisturbed crowd far from the tracer enter. The assumption of a localized disturbance is not a theorem; it is supported by the simulations of Fig.~4 of the main text and Table~\ref{tab:models}, and it fails when the disturbance grows without bound (see below).\\

\noindent\underline{$\bullet$  \bf Einstein relation.}  For small $F$, $v=D_kF$: the mobility equals the diffusion coefficient of the law, as the Einstein relation requires. Conversely, the Einstein relation holds for a tracer in any reversible environment~\cite{LebowitzRost1994}, so Eq.~\eqref{eq:Sdrift} combined with it gives $D_k=1/\langle R\rangle$ independently of Sec.~\ref{sec:derivation} (up to the interchange of the limits $F\to0$ and $t\to\infty$).\\

\noindent\underline{$\bullet$  \bf Known limits.} For a frozen crowd, Eq.~\eqref{eq:Sdrift} is the velocity of a biased walker among symmetric random barriers~\cite{Derrida1983}. In the model of Ref.~\cite{Cividini2016} the tracer hops into holes at rates $r_{k0}e^{\pm F/2}$ and exchanges with bath particles at rates $\epsilon\,r_{k0}e^{\pm F/2}$, which is a force $F$ with $r_{k1}=\epsilon r_{k0}$. Equation~\eqref{eq:Sdrift} then becomes $v=2r_{k0}\sinh(F/2)/(1-\rho+\rho/\epsilon)$, the velocity obtained there by a factorization approximation, which is therefore exact for $L\to\infty$. For $\epsilon=0$ (single file) $v=0$, consistent with the known decay of the velocity as $t^{-1/2}$~\cite{Burlatsky1996,Landim1998}.\\

\noindent\underline{$\bullet$  \bf When the disturbance is not localized.} If hops into holes and exchanges with particles are biased in opposite directions, which no single force does, the tracer can build a jam of macroscopic size ahead of it, and $v$ vanishes for $L\to\infty$ at finite overtaking rates~\cite{Miron2020}. The fair-crossing step then fails, although $Y_t$ still drifts at a constant rate: the tracer crosses holes forwards and particles backwards, without net motion.

\section{Continuum: hard rods with permeable contacts}
\label{sec:continuum}

\emph{Tonks mapping.} Rods of species $k$ have length $\sigma_k$ and free diffusion coefficient $\Delta_k$; neighbours at contact exchange places with permeability $\kappa_{ij}$, the pair keeping the segment it occupies, so that a rod of species $k$ overtaking one of species $j$ advances by $\sigma_j$ while its partner moves back by $\sigma_k$. Deleting the lengths of all rods to the left of each rod maps the system onto point particles on a line of length $L(1-\phi)$, $\phi=\sum_jn_j\sigma_j$, with the same gaps, free diffusion and contact condition, at densities $n_j/(1-\phi)$. There the point-particle law holds, $1/D_k^{\rm red}=1/\Delta_k+\sum_jn_j/[(1-\phi)\kappa_{kj}]$. The real displacement is the reduced one plus $\sigma_j$ for every net crossing of a type-$j$ rod, $X=X_{\rm red}+\sum_j\sigma_jN_j$, and by the counting identity $N_j=n_jX_{\rm red}/(1-\phi)+o(\sqrt t)$. Hence $X=X_{\rm red}/(1-\phi)$ and $D_k=D_k^{\rm red}/(1-\phi)^2$, which is the continuum law of the main text.

\emph{Permeability in a discrete-time simulation.} Rods are moved one at a time with Gaussian steps of variance $2\Delta_k\delta t$, $N$ attempts per time step. A step that would cross a neighbour of species $j$ is accepted with probability $P_{kj}$, the exchange being carried out as above, and rejected otherwise; a step that would cross two neighbours is rejected. The proposal is symmetric, so the uniform measure on non-overlapping configurations is stationary. A Gaussian step of standard deviation $\sqrt{2\Delta\delta t}$ attempts to cross a contact with mean rate $p\sqrt{\Delta/(\pi\delta t)}$ per unit contact density $p$; both members of a pair attempt, so comparison with the contact condition of the main text gives
\begin{equation}
\kappa_{kj}=P_{kj}\,\frac{\sqrt{\Delta_k}+\sqrt{\Delta_j}}{\sqrt{\pi\,\delta t}}\,\big[1+O(\sqrt{\delta t})\big] .
\end{equation}
We fix $\kappa_{kj}$ and set $P_{kj}$ accordingly; convergence is checked by halving $\delta t$.

\section{Simulation methods and parameters}
\label{sec:methods}

\emph{Models 1--7.} Lattice Models 1--7 of Figs.~3(b), 4(b) of the main text are listed in Table~\ref{tab:models}; Models 1, 3, 6 and 7 are also those of Fig.~5 of the main text. Tracer species $k$, densities and nonzero exchange rates (omitted rates are zero). In Model-6 the C particles are immobile ($r_{C0}=r_{CC}=r_{BC}=0$); in Model-7 holes and C particles move only when an A particle overtakes them. ``Law'': $1/D_k=\sum_j\rho_j/r_{kj}$ and $v=2D_k\sinh(F/2)$. Velocities $v$ of a single tracer driven by the force $F=3$. 
Lattice Models 1--7 of Figs.~3(b), 4(b) and~5.
\begin{table}[h]
\caption{Models 1--7 (Sec.~\ref{sec:methods}): densities, nonzero rates, and $D_k$ and $v$ ($F=3$) from the law and from simulations.}
\label{tab:models}
\begin{ruledtabular}
\small
\begin{tabular}{lcllcccc}
model & tracer & $(\rho_A,\rho_B,\rho_C)$ & nonzero rates & $D_k$ (law) & $D_k$ (sim) & $v$ (sim) & $v$ (law)\\
\hline
Model-1 & A & $(0.3,0.3,0)$ & $r_{A0}=1$, $r_{B0}=0.3$, $r_{AA}=2$, $r_{AB}=0.5$, $r_{BB}=0.1$ & 0.870 & 0.8696 & 3.6929 & 3.703\\
Model-2 & B & $(0.3,0.3,0)$ & as Model-1 & 0.203 & 0.2027 & 0.8589 & 0.863\\
Model-3 & B & $(0.3,0.3,0)$ & as Model-1, with $(r_{B0}, r_{BB})=(9,3)$, 30 times larger & 1.343 & 1.3433 & 5.6958 & 5.720\\
Model-4 & A & $(0.01,0.5,0)$ & $r_{A0}=3$, $r_{B0}=1$, $r_{AA}=1$, $r_{AB}=2$ & 2.362 & 2.3622 & 10.0410 & 10.060\\
Model-5 & A & $(0.3,0.3,0)$ & $r_{A0}=4$, $r_{B0}=0.3$, $r_{AA}=3$, $r_{AB}=4$ & 3.636 & 3.6364 & 15.4891 & 15.486\\
Model-6 & A & $(0.1,0.3,0.1)$ & $r_{A0}=r_{B0}=1$, $r_{AA}=r_{BB}=1$, $r_{AB}=0.5$, $r_{AC}=0.2$ & 0.588 & 0.5882 & 2.4906 & 2.505\\
Model-7 & A & $(0.05,0,0.4)$ & $r_{A0}=1$, $r_{AA}=1$, $r_{AC}=0.2$ & 0.385 & 0.3846 & 1.6434 & 1.638\\
\end{tabular}
\end{ruledtabular}
\end{table}

\emph{Lattice simulation.} Kinetic Monte Carlo on a ring of $L=20000$ sites by uniformization: a bond is chosen at random, the exchange is accepted with probability $r_{ij}/r_{\max}$, and time advances by $1/(Lr_{\max})$ per attempt. All particles are tracers. After a thermalization time $200$, unwrapped displacements are recorded at logarithmically spaced times up to $T=16384$, and $D_k$ is obtained by fitting $\langle X_t^2\rangle/2t=D_k+a\,t^{-1/2}$ over $256\le t\le T$. Error bars come from independent runs. The initial configuration is drawn from the product measure, which is stationary for every choice of rates.

\emph{Continuum simulation.} Rods on a ring of length $800$, updated as in Sec.~\ref{sec:continuum} with $\delta t=10^{-3}$, $T=1024$, and the same fit over $32\le t\le T$.

\emph{Driven tracer.} A single tagged particle is driven by the force $F$; its moves and the crowd's are treated as two channels, so that the cost does not grow with $e^{F/2}$. Rings of $L=20000$ sites, thermalization with the force on for a time $500$, $v=X_T/T$ with $T=16384$, averaged over   ten or more  runs.

\emph{Changing identities.} A single tagged particle, which never changes type, on a ring of $L=10^3$ sites; all other particles switch as in Sec.~\ref{sec:validity}. A switching attempt is made at a random site and accepted with probability proportional to the switching rate of the particle found there. Thermalization for a time $200$, displacements up to $T=4096$, the fit of $D_k$ above over $256\le t\le T$, applied to $\langle X_t^2\rangle$ averaged over $20$ independent runs, and error bars from the spread of $100$ such batches ($2000$ runs in all).

\section{A product measure is not enough}
\label{sec:validity}

The law needs the identities of the objects to be conserved, even when everything else is kept. To show this, let every particle other than the tracer change its species, $j\to i$ ($i\ne j$, both $\ge1$), at rate
\begin{equation}
w_{ji}=\omega\,\frac{\rho_i}{\rho_p-\rho_k},\qquad \rho_p=\sum_{j\ge1}\rho_j ,
\label{eq:Sswitch}
\end{equation}
independently of its neighbours; holes and the tracer never change. For two species and tracer A this is $A\to B$ at rate $\omega$ and $B\to A$ at rate $\omega\rho_A/\rho_B$; in general a particle of the tracer's species loses its identity at the total rate $\omega$, which fixes the time scale. Since $\rho_jw_{ji}=\rho_iw_{ij}$, each particle's type is a reversible Markov chain with stationary probabilities $\rho_j/\rho_p$. Switching acts on one particle at a time and never depends on its neighbours, and exchanges only move types around, so the product measure with densities $\rho_j$ stays stationary, also in the frame of the tracer, and the tracer sees the same composition at every instant as without switching.

\emph{What fails.} Step (ii) of Sec.~\ref{sec:derivation} is unchanged: $Y_t$ is still a martingale with $\langle Y_t^2\rangle=2\langle R\rangle t$, because the drift vanishes in every configuration and the composition around the tracer is the same. But $Y_t$ records the type of each object at the moment it was crossed, and an object can change type afterwards. The tracer preferentially crosses a neighbour while it has a fast type, so the recorded types are biased towards fast types, whereas the present types of the same objects, now in the stretch between the start and the tracer, are a fair sample. In Eq.~\eqref{eq:Scount} the difference $N_j-H_j-Q_j$ is then the net number of type changes inside the stretch, of order $|X_t|$ rather than $O(1)$, and the counting identity fails.

\emph{Limits.} For $\omega\to0$ the law is recovered. For $\omega\to\infty$ the type of a particle neighbour is renewed many times during each attempt of the tracer to overtake it, so the tracer exchanges with a particle neighbour at the averaged rate
\begin{equation}
\tilde r_k=\frac{1}{\rho_p}\sum_{j\ge1}\rho_jr_{kj} ,
\end{equation}
whatever the configuration, while holes keep their identity. The tracer then moves in a crowd of two conserved types, holes and particles, with rates $r_{k0}$ and $\tilde r_k$, to which the law applies:
\begin{equation}
\frac{1}{D_k}=\frac{\rho_0}{r_{k0}}+\frac{\rho_p}{\tilde r_k} ,
\label{eq:Sannealed}
\end{equation}
Eq.~(14) of the main text. It is a harmonic mean over holes and an arithmetic mean over the particle species. By the inequality between arithmetic and harmonic means, $\rho_p/\tilde r_k\le\sum_{j\ge1}\rho_j/r_{kj}$, so fast switching speeds the tracer up, with equality only if the tracer's rates with all particle species are equal; switching is then invisible to the tracer. The limit~\eqref{eq:Sannealed} does not depend on how the switching rates are chosen, as long as their stationary densities are $\rho_j$.

\emph{Simulations.} For the models of Fig.~5 of the main text the two limits are $D_k=0.870$ and $1.136$ (Model-1), $1.343$ and $2.582$ (Model-3), $0.588$ and $0.701$ (Model-6), and $0.385$ and $0.475$ (Model-7). 
The simulated $D_k$ rises from the first value to the second as $\omega$ increases. This shows two things: the limit $\omega\to0$ is continuous, joining the law at $\omega=0$, where identities never change; and a product steady state is not sufficient for the harmonic mean, which needs objects that keep their identity.

\bibliography{refs}